\documentclass[journal]{IEEEtran}
\usepackage{url}
\urldef{\RegLAMPcodeURL}\url{https://github.com/oazeybekoglu/RegLAMP}
\usepackage{graphicx}%
\usepackage{multirow}%
\usepackage{amsmath,amssymb,amsfonts}%
\usepackage{amsthm}%
\usepackage{xcolor}%
\usepackage{textcomp}%
\usepackage{manyfoot}%
\usepackage{booktabs}%
\usepackage{makecell}
\newcommand{\eg}{\textit{e}.\textit{g}.,\ }
\newcommand{\ie}{\textit{i}.\textit{e}.,\ }

\begin{document}

\title{Registration-in-the-Loop Cross-Modal Similarity Learning from Foundation-Model Features}

\author{\thanks{This work was supported by the Swedish Foundation for Strategic Research (SSF) under grant ID23-0018.
Computational resources partially provided by the National Academic Infrastructure for Supercomputing in Sweden (NAISS), partially funded by the Swedish Research Council through grant \#2022-06725.
Code is available at \RegLAMPcodeURL.
}
\IEEEauthorblockN{
Onur Ali Zeybekoglu$^{1,2}$,
David Tilly$^{2,3}$,
Orcun Goksel$^{1}$}\\[.5ex]
\IEEEauthorblockA{$^{1}$Department of Information Technology, Uppsala University, Sweden}\\
\IEEEauthorblockA{$^{2}$Department of Medical Physics, Uppsala University Hospital, Sweden}\\
\IEEEauthorblockA{$^{3}$Department of Immunology, Genetics and Pathology, Uppsala University, Sweden}
}

\maketitle

\begin{abstract}
\textit{Purpose:} Inter-modal image registration is required in many therapeutic and surgical planning and navigation procedures.
Compared to learned methods, analytical deformable registration is interpretable and largely competitive.
However, this requires hand-crafted local image similarity metrics, which may not always be optimal in cross-modal scenarios.
\textit{Methods:} We propose Registration-in-the-Loop Adaptation of Modality-Specific Projections (RegLAMP) to learn a local image similarity metric based on frozen foundation-model features.
We project pretrained features by modality-specific linear heads, which we train with supervision from landmark or segmentation annotations, and assess similarity via feature distance on this learned manifold.
Implicit differentiation through a given optimization-based registration algorithm adapts the learned metric to the method and modalities.
\textit{Results:} Using DINOv3 as the feature extractor, we evaluate inter-patient cardiac magnetic resonance to computed tomography registration on Multi-Modality Whole Heart Segmentation (MM-WHS) and intra-patient abdominal registration on AbdomenMRCT datasets.
On MM-WHS, registration with the learned metric yields 83.5\% Dice outperforming existing methods based on optimization (75.5\%), deep network training (79.6\%), or frozen foundation-model features alone (65.8\%).
On the AbdomenMRCT validation set, our method yields 90.9\% Dice as the new state-of-the-art.
\textit{Conclusion:} A similarity metric as lightweight projections of frozen foundation-model features has been incorporated in conventional optimization-based registration methods, providing an interpretable solution with minimal folding and explicit control and regularization of resulting deformation fields.
\end{abstract}

\begin{IEEEkeywords}
Deformable image registration; similarity learning; parametric total-variation; implicit differentiation
\end{IEEEkeywords}

\section{Introduction}\label{sec:intro}
Deformable image registration allows for structures identified on one image to be located and mapped on another, e.g., to plan and guide interventions such as radiotherapy and tumor ablation, or to monitor tumor shrinkage and growth.
For instance, magnetic resonance (MR) to computed tomography (CT) registration enables the assessment of tumor margins during CT-guided liver tumor ablation~\cite{tokuda2015gpu}.
In radiotherapy planning, it propagates soft-tissue information from MR to planning CT for target identification and contouring~\cite{owrangi2018mronly}.
Across modalities, the same tissue can appear very differently, which makes image similarity assessment a critical component.

Optimization-based methods combine an image similarity measure with explicit deformation regularization.
Handcrafted metrics such as mutual information (MI) and modality independent neighborhood descriptor (MIND)~\cite{heinrich2012mind} require no training but are not method- or modality-tailored.
Deep-learned registration solutions typically predict the deformation itself, trained with annotations~\cite{ding2022biregnet} or on large, diverse datasets~\cite{demir2024multigradicon}.
They are often harder to interpret~\cite{accessible2026ptvreg} and provide limited control over the regularity of the deformation~\cite{niethammer2019metric}.
To bridge this gap, pretrained representations were used within iterative registration frameworks, such as frozen DINO descriptors~\cite{song2024dinoreg,song2025dinoreg}, segmentation-network features~\cite{boussot2025impact}, and features learned from synthetic data~\cite{dey2025anatomix}.
Other works learn representations for cross-modal correspondence by contrastive learning~\cite{pielawski2020comir} or fit modality-specific projections of frozen features to correspondences~\cite{tombak2026voxcor}. 

The representations above use features pretrained independently of registration.
This is potentially suboptimal, because registration uses the similarity only through the minimum of an energy that also contains the regularizer and that an optimizer approaches on coarse-to-fine grids.
A similarity that matches corresponding voxels well in isolation can therefore still be too weak or too strong against the regularizer, or have an energy landscape whose minimum the optimizer misses.
Training end-to-end with the inline registration process instead allows the resulting image alignment to guide the metric learning.
This principle was demonstrated by learning MR--CT cross-modal features for regularized iterative descent in~\cite{blendowski2021suits}.
Implicit differentiation through an iterative optimizer was used to train features from scratch on monomodal brain MR and lung CT images~\cite{jena2024dio}, approximating the inverse Hessian by the identity, whereas we solve the Hessian system with conjugate gradients (Sec.~\ref{sec:ift}).
A registration regularizer was learned jointly with the registration parameters in~\cite{niethammer2019metric}.
In short, features have been learned through an optimization-based registration but not from foundation-model features~\cite{jena2024dio,blendowski2021suits}, whereas DINO-Reg~\cite{song2024dinoreg}, IMPACT~\cite{boussot2025impact} and anatomix~\cite{dey2025anatomix} use frozen foundation-model or other pretrained features in optimization-based registration as they are, without training them on registration results.
To our knowledge, no prior work utilizes foundation-model features adapted with optimization-based registration in-the-loop for learning cross-modal image similarity.

In this work, we propose RegLAMP (Registration-in-the-Loop Adaptation of Modality-Specific Projections), which learns modality-pair-specific image similarity measures by mapping frozen foundation-model features into a modality-agnostic metric space.
We investigate this approach for MR--CT registration using DINOv3 features~\cite{simeoni2025dinov3}.
We use the frozen feature extractor of DINOv3 because self-supervised vision transformer (ViT) patch descriptors capture both the local structure and the semantic context, supporting the identification of dense correspondence between images~\cite{simeoni2025dinov3}.
Their applicability to medical image registration without medical-image pretraining has also been demonstrated.
For example, registration with frozen DINOv2 features has been reported to outperform MIND-based ConvexAdam and the same pipeline with MedSAM or masked-autoencoder features in abdominal MR--CT registration~\cite{song2025dinoreg}.
By contrast, ImageNet-trained convolutional neural networks have been shown to be biased towards texture~\cite{geirhos2019texture}, which differs strongly between MR and CT.

Two modality-specific linear heads map the features into a shared space, where cosine distance defines the registration data term for image similarity.
We train these heads via supervision from annotations, with losses back-propagating through a state-of-the-art conventional iterative registration method, pTVreg~\cite{vishnevskiy2017isotv,accessible2026ptvreg}, which parametrizes deformation on coarse-to-fine grids regularized via isotropic total-variation (TV) and solved using Alternating Direction Method of Multipliers (ADMM).
An approximate, damped implicit gradient updates the heads without unrolling the optimization iterations.
The similarity is hence adapted for optimal alignment given the method and parametrization, while a powerful pretrained feature extractor can remain fixed.
At test time, the same process is used via forward inference with the learned projection heads.

We evaluate MR--CT registration both for cardiac images on the Multi-Modality Whole Heart Segmentation (MM-WHS) dataset~\cite{zhuang2019mmwhs} and for abdominal images on the AbdomenMRCT validation set~\cite{hering2023learn2reg}.
Comparisons against baselines and established methods are provided by running them on these same dataset image pairs.
Ablations study method components, \eg end-to-end training through the registration pipeline.

\section{Methods}\label{sec:method}

\begin{figure*}[t]
\centering
\includegraphics[width=\textwidth]{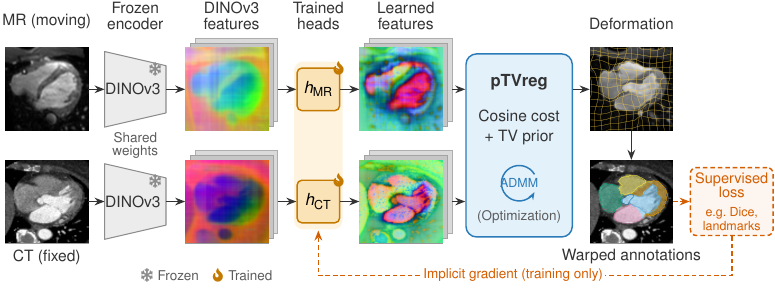}
\caption{Method overview on an MM-WHS test pair.
A frozen DINOv3 ViT-S/16 encodes both volumes slice-wise. Linear heads $h_{\mathrm{MR}}$, $h_{\mathrm{CT}}$ project its features to $q$ channels. pTVreg registers the projections with a cosine cost under isotropic TV.
Training only (dashed): a supervised loss gives an implicit gradient at each level's endpoint $\mathbf k^\star$ that updates the heads.}\label{fig:architecture}
\end{figure*}

\subsection{Foundation-model features and modality-specific heads}\label{sec:features}\label{sec:similarity}
Each voxel is described by frozen DINOv3 features~\cite{simeoni2025dinov3}, a 384-dimensional feature vector from the ViT-S/16 model.
DINOv3 expects 2D images, so we process the volume slice-by-slice along each of its three axes.
Each slice, with intensities in $[0,1]$, is replicated to the three color channels and normalized consistently with DINOv3 pretraining.
The ViT splits the slice into patches of $16\times16$ pixels and returns one feature vector (patch token) per patch.
For most relevant modalities, this is relatively coarse compared to the structures to be aligned.
We therefore enlarge each slice $a$-fold by bilinear interpolation before the ViT ($a=6$ on AbdomenMRCT, 8 on MM-WHS), so that one patch covers $16/a$ voxels per side (2.7 and 2 voxels), and interpolate the patch tokens bilinearly back to the voxel grid of the slice.
Averaging over the three views gives each voxel one feature vector that combines the in-plane context of all three slice orientations.
Since the extractor is frozen, these features can be computed once per volume at initialization, and training operates only on the linear heads below, not through the ViT or the averaging.

The DINOv3 features vary smoothly at the voxel scale and mainly encode semantic context rather than exact intensity edges.
To complement them, further per-voxel features can be concatenated to the feature vector.
Inspired by earlier registration frameworks~\cite{song2024dinoreg,dey2025anatomix}, we append two such features:
The first is the locally normalized image (\ie the image minus its local mean, divided by local standard deviation, both from a Gaussian window with $\sigma=2$ voxels).
It describes fine local structure independently of the local brightness and contrast.
The second is the image itself, which maintains absolute intensity information.
The resulting feature vector at voxel $\mathbf x$ becomes $\mathbf F(\mathbf x)\in\mathbb R^{n}$, with $n=384+2=386$.

The above vectors do not necessarily coincide for the same anatomical locations between modalities, since they display intensities and textures, but they share semantic content, such as the identity and shape of anatomical structures.
Hence, we learn a separate projection per modality to bring them into a shared space:
Two linear heads $h_{\mathrm{MR}},h_{\mathrm{CT}}:\mathbb R^{n}\to\mathbb R^{q}$ ($q=8$, Table~\ref{tab:ablations}b), applied per voxel, map each image by the head of its modality to a stack $\mathbf P_{\mathrm f}$ or $\mathbf P_{\mathrm m}$, on which the registration builds its pyramid. On level $l$, a registration data term based on local image dissimilarity is then defined as
\begin{equation}\label{eq:data}
\mathcal D_\theta^{l}(\mathbf k)=g_l\,\nu_l\!\sum_{\mathbf x\in\Omega_l}\! M_l(\mathbf x)
\Big[1-\cos\big(\mathbf P^{l}_{\mathrm f}(\mathbf x),\mathbf P^{l}_{\mathrm m}(\phi_{\mathbf k}(\mathbf x))\big)\Big],
\end{equation}
where $g_l=g_0\,e^{2\tanh s_l}$, $\Omega_l$ is the voxel grid of the fixed image on level $l$, $\phi_{\mathbf k}$ the deformation of Sec.~\ref{sec:solver}, $M_l$ a mask for registration relevant region computed at initialization (in MM-WHS, the intersection of voxels with MR$>$0 and CT$>$-1024\,HU; in AbdomenMRCT, the union of challenge-provided abdomen masks), $\nu_l$ the voxel volume, and $g_l$ the gain for weighting parameterized by learnable $s_l$ (initialized to 0 so that $g_l=g_0$, and stays within $g_0e^{-2}<g_l<g_0e^{2}$).
The cosine compares only the directions of the projected vectors, so their magnitudes, which may differ between modalities and regions, do not affect the cost.
For unit vectors, $1-\cos$ equals half their squared distance: it acts like a squared difference for similar vectors but stays bounded for dissimilar ones, so that locations without a counterpart in the other image cannot dominate the energy.

Both heads start identical, from an annotation-free principal component analysis (PCA) of DINOv3 features of the MR and CT training images: $q-1$ rows hold the leading principal directions, the last the locally normalized intensity at their median spread.
For $q=8$, $\theta$ consists of the 6,192 weights and biases of these lightweight projections and one gain per pyramid level (frozen on MM-WHS).

\subsection{Registration model and optimization}\label{sec:solver}

For learning the metric in a method- and modality-specific manner, we train it within a registration method in-the-loop. 
To that end, we adopt pTVreg~\cite{vishnevskiy2017isotv}, specifically its PyTorch implementation~\cite{accessible2026ptvreg} to integrate into training, as a representative optimization-based registration algorithm with an explicit regularizer. 
On the grid $\Omega$ of the fixed image, the moving image is warped by $\phi_{\mathbf k}(\mathbf x)=\mathbf x+\mathbf u_{\mathbf k}(\mathbf x)$, where the flow field $\mathbf u_{\mathbf k}=B(\mathbf k)$ interpolates the control-point displacements $\mathbf k$ (grid spacing $K$ voxels) with the first-order B-spline operator $B$.
On pyramid level $l$, $\mathbf k$ minimizes
\begin{equation}\label{eq:energy}
E_l(\mathbf k;\theta)=\mathcal D_\theta^{l}(\mathbf k)+\lambda\,\eta\,\big\|D(\mathbf k)\big\|_{2,1}+\beta\,\mathcal L_{\mathrm{Jac}}(\mathbf u_{\mathbf k}),
\end{equation}
where $\mathcal D_\theta^{l}$ is the data term of Eq.~\eqref{eq:data}, $D(\mathbf k)$ holds $3$$\times$$3$ forward differences of the displacements at every control-grid position, $\|\cdot\|_{2,1}$ sums their Frobenius norms (isotropic TV~\cite{vishnevskiy2017isotv}), $\eta$ is the volume of one control-grid cell, and the dense Jacobian penalty \mbox{$\mathcal L_{\mathrm{Jac}}(\mathbf u)=\sum_{\Omega}\big[(0.5-j)_+^2+(j-4)_+^2\big]$} of $j=\det(\mathbf I+\nabla\mathbf u)$ has weight $\beta\ge0$.
The energy is minimized by ADMM as in~\cite{accessible2026ptvreg}, over an image pyramid scaled by a factor of 0.7 between levels, where the solution of each level initializes the next.

\subsection{Training through registration via implicit differentiation}\label{sec:ift}

The process has two levels: the registration optimization including the metric is the inner problem, and a supervised loss acts on its result at the outer level, while this loss is back-propagated to the metric.
For an annotated pair, let $\mathbf k_l^\star(\theta)$ be the approximate minimizer of $E_l(\cdot\,;\theta)$ reached by ADMM at level $l$. The outer loss $\mathcal L$ supervises every level, scoring its flow field at full resolution as $\mathcal L_l$$=$$\mathcal L(\mathbf u_{\mathbf k_l^\star})$.
A training step first registers the pair with $\theta$ fixed, exactly as at test time, and stores each endpoint $\mathbf k_l^\star$.
Instead of backpropagating through ADMM iterations, we treat $\mathbf k_l^\star$ as a stationary point of a smoothed energy $\tilde E_l$, in which each norm in $\|D(\mathbf k)\|_{2,1}$ becomes $\sqrt{\|\cdot\|_F^2+\varepsilon_{\mathrm{TV}}}$ with $\varepsilon_{\mathrm{TV}}$$=$$5$$\times$$10^{-3}$ herein.
The implicit function theorem~\cite{jena2024dio} gives
\begin{equation}\label{eq:hypergrad}
\begin{split}
\frac{\mathrm d\mathcal L_l}{\mathrm d\theta}
\approx&-\Big(\frac{\partial^2\tilde E_l}{\partial\mathbf k\,\partial\theta}\Big)^{\!\top}\mathbf v,\\
(\mathbf H+\mu\mathbf I)\,\mathbf v=\nabla_{\mathbf k}\mathcal L_l, &\qquad
\mathbf H=\nabla^2_{\mathbf k}\tilde E_l(\mathbf k_l^\star;\theta),
\end{split}
\end{equation}
with a Tikhonov damping $\mu\ge0$.
We solve for $\mathbf v$ with at most 20 conjugate-gradient (CG) iterations, using Hessian-vector products by double backpropagation.
Because ADMM stops early and the data term is non-convex, $\mathbf k_l^\star$ is only approximately stationary and $\mathbf H$ can be indefinite, so $\mu$ is increased when CG meets negative curvature or converges poorly.
Eq.~\eqref{eq:hypergrad} hence provides an approximate implicit gradient, also ignoring for simplicity that each level initializes the next.
The per-level gradients are normalized to unit norm, summed, and clipped at norm 5 for stability, and Adam updates $\theta$ using this sum, which is therefore not the exact gradient of $\sum_l\mathcal L_l$.

\subsection{Supervision via annotations}
For annotations in the form of semantic segmentation, let $S_{\mathrm f}$ and $S_{\mathrm m}$ be the one-hot maps of the $C$ annotated structures, and $S^{\phi}_{\mathrm m}=S_{\mathrm m}\circ\phi$ the moving maps warped trilinearly by $\phi=\mathrm{id}+\mathbf u$.
The outer loss combines soft Dice with the dense Jacobian penalty, $\mathcal L(\mathbf u)=\mathcal L_{\mathrm{Seg}}(\mathbf u)+0.1\,\mathcal L_{\mathrm{Jac}}(\mathbf u)/|\Omega|$, where $|\Omega|$ is the number of voxels and $\mathcal L_{\mathrm{Seg}}(\mathbf u)=1-\frac{1}{C}\sum_{c=1}^{C}2\langle S_{\mathrm f,c},S^{\phi}_{\mathrm m,c}\rangle/\langle S_{\mathrm f,c}+S^{\phi}_{\mathrm m,c},\mathbf 1\rangle$ is the standard averaged Dice loss.
Annotations are only used during metric training, not for test-time registration.

\section{Experimental setup}\label{sec:experiments}

\subsection{Datasets and splits}\label{sec:data}
We evaluate the method on two MR--CT tasks with different anatomy: %

\emph{AbdomenMRCT}~\cite{hering2023learn2reg} contains abdominal MR (fixed) and CT (moving) image pairs of the same patient (2\,mm voxels), semantic segmentations of four organs, and a per-image foreground mask (so-called coarse ROI mask) marking the entire abdominal cavity for registration algorithms to focus their attention while avoiding outside artifacts.
We use the union of fixed and moving ROI masks as $M_l$ in \eqref{eq:data} to limit metric computations, similarly to the compared methods such as~\cite{siebert2021convexadam}.
We train on 5 subjects (0001--0005) and 10 %
annotated pairs from Combined Healthy Abdominal Organ Segmentation (CHAOS) MR and Beyond the Cranial Vault (BCV) CT images per epoch. CHAOS and BCV are public organ-segmentation challenges whose scans are part of the AbdomenMRCT release; each such pair joins an MR and a CT of two different patients, drawn randomly per epoch. We first affinely pre-align the images based on (hand-crafted) MIND features with self-similarity context (MIND-SSC)~\cite{heinrich2013ssc}, computed inside the fixed ROI masks and initialized by translation of ROI-mask centroids.
We evaluate on the validation pairs 0006--0008, as the test annotations are not public for evaluation.

\emph{MM-WHS}~\cite{zhuang2016mmwhs,zhuang2019mmwhs} (inter-patient) has 20 MR and 20 CT volumes of different patients (seven cardiac structures) %
with isotropic 2\,mm spacing, affinely aligned to a common space by the challenge organizers. Every method registers MR (moving) to CT (fixed).
Each fold of a 4-fold cross-validation split per patient was trained on all 225 MR--CT pairs of 15+15 images and tested on all 25 pairs of the remaining 5+5, \ie every test MR with every test CT of the fold (100 test pairs in total).

\subsection{Baselines, evaluation metrics, and implementation}\label{sec:baselines}

{\bf Baselines.} The results of cLapIRN~\cite{mok2022clapirn} were taken from its publication.
Remaining baselines were either taken from their public code or re-implemented to run on the MM-WHS test pairs and were evaluated identically to each other and our method.
\emph{Training-free} (not trained on the evaluated setting): ANTs SyN with MI~\cite{avants2008syn}, multiGradICON~\cite{demir2024multigradicon} with instance optimization (IO) tuned per fold, and SynthMorph~\cite{hoffmann2022synthmorph} zero-shot as in~\cite{dey2025anatomix}.
DINO-Reg~\cite{song2024dinoreg} and IMPACT~\cite{boussot2025impact} (Elastix 5.3) were run in the authors' configuration and retuned per fold (hence with optimistic results not to penalize the baselines).
ConvexAdam with MIND-SSC~\cite{siebert2021convexadam} or with anatomix + MIND features~\cite{dey2025anatomix} were also retuned per fold.
For pTVreg, its original local normalized cross-correlation (LCC) metric and, as an alternative, MIND-SSC with a cosine cost were tested.
For MIND-SSC, the data-term weight was additionally tuned on each fold's training pairs separately using \cite{dey2025anatomix}'s folding rule, \ie selecting the setting with the highest mean Dice for mean folding $<0.5$\,\%. %
\emph{Annotation-supervised:} FGRA-Reg~\cite{guo2026fgrareg} used the authors' original code (DINOv3 ViT-B guidance, Dice supervision, 400 epochs) retrained per fold. 
We ported the public code for BiRegNet~\cite{ding2022biregnet} to PyTorch and trained it for 45{,}000 iterations per fold on the 225 training pairs, also improving it with an added bending penalty (the original had none) for a fairer comparison.

{\bf Contrastive control.} To isolate the effect of registration in the loop, the same PCA-initialized heads are trained on each fold's training images and annotations without registration.
This used a symmetric cross-modal contrastive loss (temperature 0.1) on the unit-normalized head outputs.
Voxels are considered as positive contrastive pairs when their annotations match, and negative otherwise. 
The heads were trained using RegLAMP's learning-rate schedule for 2{,}000 Adam iterations, each step utilizing 2{,}048 randomly-drawn class-balanced voxels per modality.

\label{sec:metrics}%
{\bf Evaluation.} Dice is averaged over structures per pair, folding is the percentage of voxels with Jacobian determinant $J=\det\nabla\phi\le0$, and SDlogJ reports the standard deviation of $\log(J+3)$~\cite{hering2023learn2reg}. AbdomenMRCT~\cite{hering2023learn2reg} comparisons report the 95th-percentile Hausdorff distance (HD95).
On MM-WHS, paired Dice differences and comparisons are reported for the total of 100 test pairs.
95\%--confidence intervals (CI95) of mean differences are reported over 10{,}000 bootstrap replicates, each resampling by replacing the five MR and the five CT test images of every fold (independently per modality) and averaging over the pairs.
%Each test image is paired with the five test images of the other modality in its fold, \ie it appears in five test pairs. Per-image comparisons average Dice over these five pairs, so that every image counts once: one value for each of the 20 MR and, separately, each of the 20 CT images.

{\bf Implementation.}\label{sec:impl} We use $\lambda=0.3$ and $K=8$ voxels, $\beta=0$ with gains learned from $g_0=3$ (AbdomenMRCT), and $\beta=1$ with gains frozen at $g_0=2$ (MM-WHS).
On MM-WHS, $\lambda$, $K$, $a$, $g_0$ and the CT window were chosen on the training pairs, and $q=8$ was fixed beforehand (Table~\ref{tab:ablations}b). The gains are frozen there because learned gains raised the folding above 0.5\,\% after one epoch.
Adam trains heads and gains with cosine-decayed learning rates $10^{-3}$ and $10^{-2}$, one pair per step, for 16 epochs on AbdomenMRCT and 10 on MM-WHS and the model after the last epoch is evaluated.
Intensities are linearly mapped to $[0,1]$: CT by the window $[-200,300]$\,HU (AbdomenMRCT) or $[-200,600]$\,HU (MM-WHS), MR by its 0.5 and 99.5 percentiles.
On one NVIDIA GH200 GPU, the training takes about 8\,h on AbdomenMRCT and 21--25\,h per MM-WHS fold, and an MM-WHS registration $\approx$30\,s per pair.
\section{Results}\label{sec:results}

\begin{table}[t]
\caption{Inter-patient MR to CT registration results for supervised (Sup) and training-free methods on the 100 MM-WHS~\cite{zhuang2019mmwhs} test pairs.
Dice: mean$\pm$standard deviation and median over pairs.
DINO-Reg and FGRA-Reg exceed the 0.5\,\% folding limit of our selection rule.
Best Dice and median are in bold.}\label{tab:mmwhs_main}
\resizebox{\linewidth}{!}{
{\renewcommand{\arraystretch}{1.2}\def\sd#1{{\fontsize{5.5}{6}\selectfont$\pm$#1}}%
\begin{tabular}{@{}c@{\hspace{4pt}}lcccc@{}}
\toprule
& Method & \makecell{Dice\\ (\%)} & \makecell{Median\\ (\%)} & \makecell{$J{\le}0$\\ (\%)} & SDlogJ \\
\midrule
& Initial (affine) & 60.4\sd{8.6} & 62.4 & -- & -- \\
\midrule
\multirow{9}{*}{\rotatebox[origin=c]{90}{\footnotesize Training-free}}
& DINO-Reg~\cite{song2024dinoreg} & 65.8\sd{8.8} & 68.0 & 0.68 & 0.140 \\
& ANTs SyN (MI)~\cite{avants2008syn} & 66.7\sd{8.2} & 68.8 & 0.00 & 0.065 \\
& pTVreg (LCC)~\cite{vishnevskiy2017isotv,accessible2026ptvreg} & 71.7\sd{8.5} & 73.2 & 0.12 & 0.091 \\
& IMPACT (MIND-SSC)~\cite{boussot2025impact} & 72.0\sd{7.7} & 73.6 & 0.32 & 0.101 \\
& SynthMorph~\cite{hoffmann2022synthmorph} & 72.0\sd{8.0} & 72.8 & 0.00 & 0.123 \\
& pTVreg (MIND-SSC) & 72.1\sd{6.6} & 73.4 & 0.43 & 0.126 \\
& multiGradICON + IO~\cite{demir2024multigradicon} & 73.2\sd{6.2} & 74.0 & 0.00 & 0.141 \\
& ConvexAdam (MIND-SSC)~\cite{siebert2021convexadam} & 74.6\sd{6.3} & 75.9 & 0.26 & 0.129 \\
& anatomix + ConvexAdam~\cite{dey2025anatomix} & 75.5\sd{5.7} & 76.3 & 0.31 & 0.127 \\
\midrule
\multirow{3}{*}{\smash{\rotatebox[origin=c]{90}{\footnotesize Sup.}}}
& BiRegNet~\cite{ding2022biregnet} & 74.9\sd{5.7} & 75.6 & 0.12 & 0.131 \\
& FGRA-Reg~\cite{guo2026fgrareg} & 79.6\sd{5.1} & 80.4 & 1.24 & 0.158 \\
& RegLAMP (ours) & \textbf{83.5}\sd{3.8} & \textbf{84.2} & 0.21 & 0.139 \\
\bottomrule
\end{tabular}}}
\end{table}

\begin{figure*}[t]
\centering
\includegraphics[width=\textwidth]{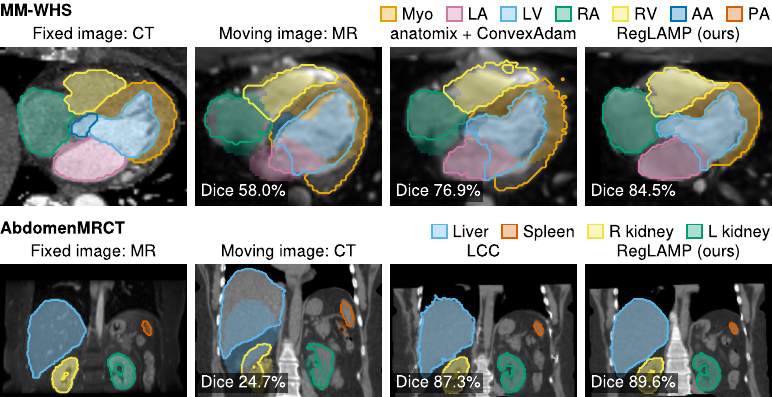}
\caption{Registration examples with Dice reported over the entire volumes.
Top: MM-WHS example on a median-performing pair (MR\,1017$\to$CT\,1008).
Bottom: AbdomenMRCT example on the worst-performing pair (0006).
Columns show fixed image; moving image before registration; registration with a competitive alternative, and the proposed method RegLAMP.
Overlays: Delineations show annotations of the corresponding image (warped for moving ones), and shaded regions show the ground-truth annotations of the fixed target image.}\label{fig:qualitative}
\end{figure*}

\textbf{MM-WHS. }
The proposed method (RegLAMP) reaches 83.5\,\% Dice at 0.21\,\% folding (Table~\ref{tab:mmwhs_main}, Fig.~\ref{fig:qualitative}).
With a per image-pair comparison, RegLAMP is superior to all training-free baselines for all pairs (SynthMorph: 99 of 100); and to BiRegNet on 98 of the 100 test pairs; and to FGRA-Reg (the strongest baseline) on 89 pairs, by 4.0 percentage points (pp) in Dice on average (CI95: 2.5--5.4\,pp).
%For a per-image comparison (averaged over the five pairs of each image), RegLAMP outperforms every other baseline for all images, and FGRA-Reg for 19/20 MR and 20/20 CT images.
Per structure Dice, RegLAMP is consistently superior for six of the seven structures, with FGRA-Reg slightly better on average for the pulmonary artery.

\begin{table}[t]
\caption{Intra-patient CT to MR registration results for supervised (Sup) and training-free methods on AbdomenMRCT~\cite{hering2023learn2reg} validation set.
Dice (mean$\pm$std) reported over the three validation pairs.
cLapIRN results are taken from its publication.
multiGradICON was omitted as its training data includes these images.
ANTs, ConvexAdam and anatomix use the same ROI masks as pTVreg and RegLAMP.
Best per column is in bold.}\label{tab:abd_main}
{\renewcommand{\arraystretch}{1.2}\def\sd#1{{\fontsize{5.5}{6}\selectfont$\pm$#1}}%
\begin{tabular}{@{}c@{\hspace{4pt}}lccc@{}}
\toprule
& Method & Dice (\%) & HD95 (mm) & SDlogJ \\
\midrule
& Initial (identity) & 31.0\sd{15.6} & -- & -- \\
\midrule
\multirow{7}{*}{\rotatebox[origin=c]{90}{\footnotesize \underline{Training-free}}}
& ANTs SyN (MI)~\cite{avants2008syn} & 82.2\sd{7.1} & 9.28 & \textbf{0.071} \\
& DINO-Reg~\cite{song2024dinoreg} & 85.2\sd{3.3} & 11.21 & 0.161 \\
& pTVreg (MIND-SSC) & 87.1\sd{3.6} & 7.42 & 0.082 \\
& ConvexAdam (MIND-SSC)~\cite{siebert2021convexadam} & 87.3\sd{3.7} & 10.53 & 0.080 \\
& pTVreg (LCC)~\cite{vishnevskiy2017isotv,accessible2026ptvreg} & 88.9\sd{1.6} & 6.85 & 0.175 \\
& SynthMorph~\cite{hoffmann2022synthmorph} & 89.0\sd{2.4} & 6.56 & 0.109 \\
& anatomix + ConvexAdam~\cite{dey2025anatomix} & 90.0\sd{1.1} & 5.07 & 0.080 \\
\midrule%
\multirow{2}{*}{\smash{\rotatebox[origin=c]{90}{\footnotesize \underline{Sup}}}}
& cLapIRN~\cite{mok2022clapirn} & 90 & 5.50 & -- \\
& RegLAMP (ours) & \textbf{90.9}\sd{1.5} & \textbf{4.77} & 0.148 \\
\bottomrule
\end{tabular}}
\end{table}

\textbf{AbdomenMRCT. }
Our proposed method RegLAMP reaches 90.9\,\% Dice on average at 0.40\,\% folding, outperforming all reported baselines (Table~\ref{tab:abd_main}).
With a per-pair comparison to the closest baseline, anatomix + ConvexAdam (90.0\,\%), RegLAMP outperforms in all tested pairs.
Against the handcrafted LCC metric implemented within the same pTVreg backbone, RegLAMP improves Dice by 2.0\,pp and HD95 by over 2\,mm.

\textbf{Ablations. }
As reported in Table~\ref{tab:ablations}(a), hand-crafted LCC in pTVreg (71.7\% Dice) is inferior to ConvexAdam (74.6\% in Table~\ref{tab:mmwhs_main}) and untrained DINOv3 foundation-model features yield poorer results (63.7\%).
Training the heads with annotations by propagating the loss through the intended registration pipeline provides a major gain of 19.8\,pp (improvement individually on all 100/100 pairs).
The same heads trained on the same images and annotations with a contrastive loss but without the registration in the loop reach only 79.9\,\%, with the data-term weight optimized by our folding rule (66.9\,\% at RegLAMP's weight), yielding 3.6\,pp lower than RegLAMP (inferior on 94/100 pairs; CI95 of 2.6--4.6\,pp).

\begin{table}[tbp]
\caption{Ablations on MM-WHS using pTVreg backbone.
(a)~Similarity and head training for 100 test pairs. %
(b)~Head output size $q$ ablated for one fold (25 test pairs). %
Dice (mean$\pm$std) for accuracy and $J\leq 0$ ratio for folding are listed, with best Dice in bold.
Per-registration times are reported including feature extraction.
}\label{tab:ablations}\centering
{\renewcommand{\arraystretch}{1.2}\def\sd#1{{\fontsize{5.5}{6}\selectfont$\pm$#1}}\setlength{\tabcolsep}{4pt}%
\begin{tabular}[t]{@{}lcccc@{}}
\multicolumn{5}{@{}l}{(a) Similarity and training} \\
\toprule
Similarity & \makecell{Anno-\\tations} & \makecell{Registration\\in training} & \makecell{Dice\\(\%)} & \makecell{$J{\le}0$\\(\%)} \\
\midrule
LCC & --- & --- & 71.7\sd{8.5} & 0.12 \\
DINOv3 (pretrained) & $\times$ & $\times$ & 63.7\sd{10.7} & 0.01 \\
\quad+ contrastive & \checkmark & $\times$ & 79.9\sd{3.3} & 0.28 \\
\quad+ RegLAMP & \checkmark & \checkmark & \textbf{83.5}\sd{3.8} & 0.21 \\
\bottomrule
\end{tabular}
\\[2ex]
\begin{tabular}[t]{@{}rccc@{}}
\multicolumn{4}{@{}l}{(b) Output size $q$} \\
\toprule
$q$ & Dice (\%) & $J{\le}0$ (\%) & Time (s) \\
\midrule
2 & 74.4\sd{7.1} & 0.10 & 29.6 \\
4 & 78.1\sd{16.6} & 0.43 & 29.3 \\
8 & 82.5\sd{2.4} & 0.31 & 29.8 \\
16 & 83.2\sd{2.1} & 0.13 & 30.4 \\
32 & 83.2\sd{2.1} & 0.09 & 31.7 \\
64 & \textbf{83.3}\sd{2.2} & 0.09 & 34.3 \\
128 & 83.2\sd{2.5} & 0.07 & 39.6 \\
\bottomrule
\end{tabular}}
\end{table}

As shown in Table~\ref{tab:ablations}(b), smaller head sizes are suboptimal, while increasing the head size results in diminishing gains and increased processing time after some point, around $q\approx16$.
\section{Discussion and conclusion}\label{sec:discussion}\label{sec:conclusion}

We have presented the use of pretrained DINOv3 foundation model image features in the image similarity metric of a traditional iterative optimization-based registration approach (pTVreg) for interpretable operation with controllable spatial regularization.
By training lightweight linear projections of these features with supervised losses back-propagated implicitly over the registration process itself, we have shown that state-of-the-art deformable registration results are obtained in two multi-modal MR-CT datasets.

When incorporated as similarity metric in pTVreg, annotation-free projections of DINOv3 features (2nd row in Tab.~\ref{tab:ablations}(a)) are seen not to be optimal registration features by themselves, inferior even to the traditional LCC metric (by 8.0\,pp Dice on MM-WHS in Tab.~\ref{tab:ablations}(a); and by 13.9\,pp on AbdomenMRCT not tabulated here). %
Instead, training DINOv3 projections through registration (RegLAMP) improves Dice by 19.8\,pp on MM-WHS.
This is attributed to the resulting similarity metric being customized in a way that the optimizer and the regularizer use it.
In comparison, a contrastive training of the projections for separating the annotated structures, despite utilizing the same training images and annotations, performs inferior to RegLAMP (by 3.6\,pp Dice).
Furthermore, without registration an optimal data-term requires eight times larger weight ($g_0$=16) and reaches only 66.9\,\% Dice using RegLAMP's weight ($g_0$=2), affirming the hypothesis that similarity learned in isolation may not scale against the regularizer in an informed way.
As they still trail RegLAMP after this reweighting, training through the registration adapts more than this balance.
Because the deformation is still obtained by minimizing an explicit energy, the TV and Jacobian regularizers govern the overall spatial smoothness.
With the TV regularizer (and, on MM-WHS, the dense Jacobian penalty) active in training as well as at test time, its effects are incorporated and taken into account in the image metric training, while folding stays low but not zero.

Although we present here supervision by semantic segmentation, landmark annotations can also be incorporated, \eg using their Euclidean distance as loss.

A potential limitation is that training requires a supervised signal, such as anatomical annotations or landmarks.
Furthermore, the ADMM inner-outer iteration schedule was not optimized herein for speed: Given that most of the roughly 30\,s per pair (Table~\ref{tab:ablations}b) is spent in the ADMM iterations rather than in the heads, this leaves room for future computational accelerations.
Toward clinical use, future work can validate the method on intra-procedural images and extend it to further modality pairs.

\bibliographystyle{IEEEtran}
\bibliography{arxiv}

\end{document}